\documentclass[journal]{IEEEtran}
\ifCLASSINFOpdf
\else
\fi
\usepackage{amssymb}

\usepackage{url}

\usepackage{graphicx}

\usepackage{amsmath}
\newtheorem{definition}{Definition}
\newtheorem{theorem}{Theorem}
\newtheorem{proof}{Proof}

\begin{document}
%
\title{Atomic Authorization for Liquidity Optimization in Cross-Border Mobile Financial Services}
%
%
%

\author{Jibanananda~Sana,
        Dola~Das,
        and~Roopak~Sinha
\thanks{J. Sana is with the Application Development \& Technology Solutions Department, Information \& Communication Technology Division, Eastern Bank PLC, Dhaka, Bangladesh. e-mail: jibananandasana.sana@ebl-bd.com}
\thanks{D. Das is with the Human Resources Division, Bangladesh Bank, Dhaka, Bangladesh. e-mail: dola.das@bb.org.bd}
\thanks{R. Sinha is with the School of Information Technology, Deakin University, Australia. e-mail: roopak.sinha@deakin.edu.au}}

%
%

\markboth{IEEE Transactions on Services Computing,~Vol.~XX, No.~XX, June~2026}%
{Sana, Das, and Sinha: Atomic Authorization for Liquidity Optimization in Cross-Border Mobile Financial Services}
%



\maketitle

\begin{abstract}
Cross-border Mobile Financial Services (MFS) remain systematically constrained by high operational costs, prolonged clearing latencies, and severe liquidity fragmentation. These factors significantly elevate aggregate settlement costs and the idle capital overhead inherent in traditional prefunded correspondent banking structures. This article tackles structural inefficiencies by introducing a secure and methodical mathematical optimization framework, along with a thorough validation roadmap for the Centralized Authorization Corridor Model (CACM) and its operational component, the Exposure-Reserved Atomic Authorization Protocol (ERAAP). Significantly extending our recently proposed foundational architecture, this manuscript introduces a formal mathematical framework to derive irreducible capital floor requirements. By compressing the settlement exposure window from days to milliseconds via a centralized corridor entity, the model completely decouples real-time transaction authorization from underlying asset-clearing loops. We introduce the Liquidity Fragmentation Index ($\Lambda$) to precisely quantify capital efficiency across independent networks. Furthermore, we specify the design of a high-performance, single-process, in-memory simulation engine within the .NET ecosystem. This engine verifies state-machine invariants and token-expiration boundaries under wide-area network (WAN) latencies without microservice operational overhead. Our mathematical formulation demonstrates that as the protocol handshake interval approaches execution bounds that are near-instantaneous, the framework enforces an optimization delta where the Liquidity Fragmentation Index ($\Lambda$) converges toward an irreducible operational floor ($\Lambda_{\min}$). In practical terms, this minimizes the prefunded capital trapped during settlement across heterogeneous networks.
\end{abstract}


%
\IEEEpeerreviewmaketitle

\section{Introduction}\label{sec:introduction}
\IEEEPARstart{C}{ross-border} retail payments still suffer from high operational costs, slow processing speeds, and structural opacity. Addressing these systemic frictions remains a key priority in the G20 roadmap to enhance cross-border payments and improve global financial interoperability \cite{bis2020enhancing}. These inefficiencies are a direct consequence of reliance on a fragmented network of bilateral correspondent banking relationships that is typical of traditional architectures \cite{fsb2020enhancing}. For instance, a standard cross-border remittance from a local tier-2 bank in Bangladesh to a regional bank in Malaysia often cannot be settled directly. Instead, the transaction must be routed through multiple global intermediary correspondent banks (typically via financial hubs like New York or London). Each intermediary ``hop" in this chain extracts a processing fee, introduces asynchronous clearing delays that can extend settlement to three to five business days, and requires every bank in the chain to maintain massive amounts of idle, prefunded capital in Nostro/Vostro accounts just to facilitate the routing. 

To alleviate this settlement risk, participating institutions must maintain significant prefunded capital reserves across many jurisdictions, resulting in pronounced liquidity fragmentation and excess capital costs. Contemporary solutions leverage Distributed Ledger Technologies (DLT) and Central Bank Digital Currencies (CBDC) to achieve decentralized validation and atomic finality \cite{maiyya2019unifying, bdf2021jura}. Multilateral initiatives, such as Project Dunbar \cite{bis2022dunbar} and Project Jura \cite{bdf2021jura}, demonstrate the potential for eliminating intermediaries via these mechanisms. However, the practical deployment of such architectures is frequently impeded by substantial governance complexities and scalability limitations. Furthermore, reconciling divergent regulatory frameworks across sovereign borders remains a primary legal hurdle for these decentralized models \cite{bdf2021jura}. Consequently, there remains a critical need for trust-minimized architectures that provide the benefits of real-time atomic settlement while remaining compatible with existing regulated financial ecosystems.

This article addresses the critical limitations of unbounded capital lockup and network latency by formalizing the Centralized Authorization Corridor Model (CACM) and its operational primitive, the Exposure-Reserved Atomic Authorization Protocol (ERAAP). The architecture decouples real-time payment authorization from the clearing of underlying assets. Unlike traditional correspondent banking, where capital remains trapped in bilateral accounts \cite{bis2020enhancing}, ERAAP employs an ``Exposure Reservation'' mechanism. This allows a central corridor to atomically lock transaction liability in milliseconds without requiring prefunding for every intermediary hop. Crucially, while our prior work \cite{sana2026secure} proposed the structural routing for this model at a high level, this article transitions that theoretical concept into a verifiable system. We explicitly enhance \cite{sana2026secure} by delineating the stringent logic of the state machine necessary for atomic execution, constructing an emulation tailored for high concurrency to isolate protocol timings, and demonstrating its efficacy against the latencies of real-world wide-area networks. By doing so, we demonstrate that ERAAP achieves the settlement finality typical of Distributed Ledgers \cite{bis2022dunbar} while remaining fully compatible with existing banking regulatory frameworks \cite{maiyya2019unifying}.

The main contributions of this article are as follows:
\begin{enumerate} 
    \item \textit{Architectural Formalization:} We formally characterize the CACM and its operational primitive, ERAAP, to explicitly include liquidity management dynamics leveraging foundational atomic transaction concepts \cite{gray1978two}, presented in Sec. \ref{sec:architecture}.
    
    \item \textit{Mathematical Optimization Model:} We develop a mathematical optimization framework to investigate cross-border liquidity dynamics and define the Liquidity Fragmentation Index ($\Lambda$) to accurately measure capital efficiency gains, presented in Sec. \ref{sec:liquidity_math}.
    
    \item \textit{Design of Validation Architecture:} We specify the experimental parameters and state-machine invariants required to validate the protocol under simulated wide-area network (WAN) latencies, and provide a complete design for a single-process, in-memory simulation engine within the .NET ecosystem, presented in Sec. \ref{sec:validation}. 
\end{enumerate}

\section{Related Work and Competitive Positioning}\label{sec:literature}

The structural modernization of financial flows across borders is currently defined by two distinct architectural paradigms: connectivity-centric interlinking models and settlement-centric tokenization platforms \cite{bis2020enhancing, fsb2020enhancing, bis2025report}. Connectivity-centric frameworks, exemplified by Project Nexus, establish a standardized coordination layer to link domestic fast payment systems through a common protocol \cite{bis2024nexus, telegeography2025state}. While these systems target end-to-end payment latencies of under sixty seconds, they primarily function as routing rails rather than architectural primitives for settlement \cite{bis2024nexus, sana2026secure}. Consequently, these models do not fundamentally resolve the capital lockup inherent in prefunded bilateral relationships, as participants must still maintain fragmented liquidity buffers to mitigate the risks of asynchronous domestic cycles \cite{bis2020enhancing, bis2024nexus}.

Alternative frameworks utilizing Distributed Ledger Technology (DLT) seek to achieve atomic finality to eliminate intermediaries \cite{bis2022dunbar, bdf2021jura}. Project Agor\'{a}, which reached its prototype conclusion in May 2026, demonstrates the integration of tokenized commercial bank deposits with tokenized central bank reserves on a two-layer shared ledger \cite{bis2026agora, bis2025report}. However, the initial prototype operates on a real-time gross settlement basis that requires the immediate locking of reserves, a process that remains liquidity intensive \cite{bis2026agora, bis2022dunbar}. In contrast, the Project mBridge MVP incorporates an algorithmic mechanism for liquidity saving that utilizes multilateral netting to reduce prefunding requirements by up to fifty percent \cite{bis2024mbridge, bis2020enhancing}. While these systems advance the state of the art in the clearing stage, they often face significant hurdles regarding regulatory reconciliation and governance across sovereign borders \cite{bdf2021jura, bis2024mbridge, bis2026agora}.

The Consensus and Commitment (C\&C) framework identifies that traditional protocols for atomic commit often suffer from high latencies in distributed environments \cite{maiyya2019unifying}. This creates a ``window of uncertainty'' where capital remains unallocated and idle \cite{maiyya2019unifying, sana2026secure}. Our preliminary work established the foundational structural routing for a centralized corridor to bridge these paradigms \cite{sana2026secure}. This article positions the CACM as a front runner in Authorization-Decoupled Optimization \cite{sana2026secure}. Unlike the gross locking found in Agor\'{a} or the settlement-stage netting used in mBridge, the ERAAP protocol atomically locks transaction liability in milliseconds via exposure reservation \cite{sana2026secure, bis2024mbridge}. By decoupling the real-time authorization handshake from the underlying asset clearing, our framework provides a verifiable method to minimize unproductive capital \cite{bis2020enhancing, sana2026secure}. As we will demonstrate in the comparative evaluation in Section \ref{sec:validation}, this decoupling allows ERAAP to significantly outperform these existing paradigms in both capital efficiency and structural latency.

\section{The Centralized Authorization Corridor Framework and ERAAP Protocol}\label{sec:architecture}
\begin{figure}[h] 
\centering 
\includegraphics[width=\linewidth]{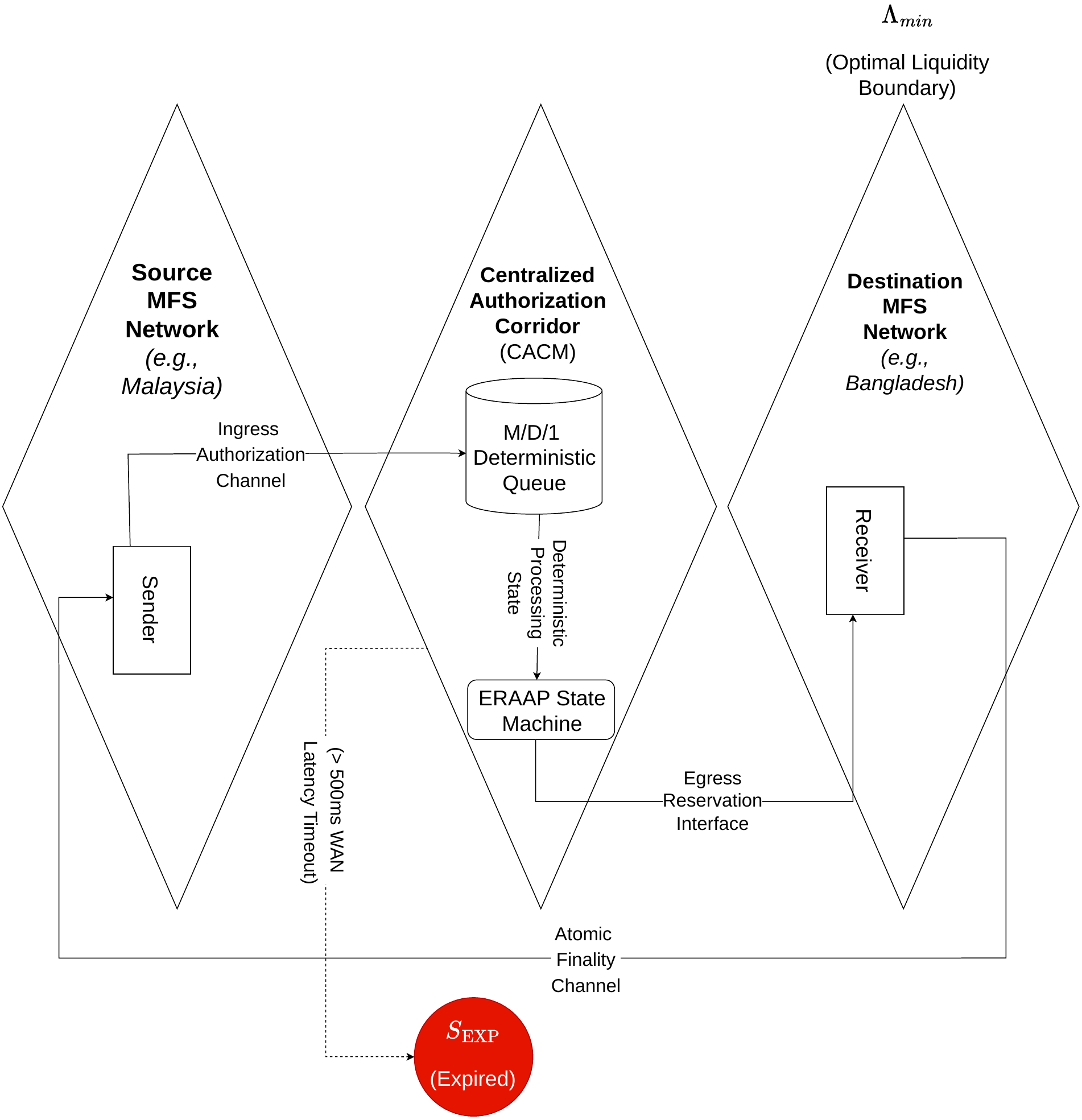} 
\caption{Architectural topology of the CACM framework illustrating the logical relationship between MFS network nodes, the centralized corridor hub, and the integration of the M/D/1 deterministic queueing stage.}
\label{fig:architecture_overview} 
\end{figure}

We formalize the CACM as a regulated digital overlay that decouples transaction authorization from the clearing of underlying assets. The structural arrangement of the framework is presented in Fig. \ref{fig:architecture_overview}. By elevating MFSPs to functional nodes within a single corridor, the system eliminates the requirement for routing through multiple layers of intermediaries \cite{bis2023nexus, sana2026secure}.

This design elevates participating MFSPs to functional nodes within a secure digital corridor, eliminating the traditional requirement for multi-layered intermediary routing \cite{bis2023nexus, sana2026secure}.

This transition is architecturally aligned with emerging multilateral interlinking initiatives, such as Project Nexus \cite{bis2023nexus}, which demonstrate that a centralized gateway can coordinate disparate domestic Fast Payment Systems (FPS) without requiring a total overhaul of national ledgers. By functioning as a technical and regulatory ``bridge'', the CACM allows participating MFSPs to maintain their existing domestic settlement models. Specifically, the framework accommodates both Real-Time Gross Settlement (RTGS) for discrete transaction finality and Deferred Net Settlement (DNS) for periodic netting cycles \cite{ioscopd377-pfmi}. Within this dual-layer architecture, the corridor hub manages the cross-border state synchronization. Consequently, this approach mitigates the ``path dependency'' of traditional correspondent banking by providing an operationally compatible transition path. By utilizing established ISO 20022 \cite{iso20022standard} messaging standards, the protocol minimizes integration friction while ensuring alignment with global financial messaging norms \cite{bis2023nexus, ioscopd377-pfmi}.

\subsection{Correspondent Bilateral Liquidity Model (CBLM) Baseline}\label{subsec:cblm}
To establish a comparative baseline for evaluating the operational efficiency of the CACM, we first formalize the prevailing cross-border settlement infrastructure as the Correspondent Bilateral Liquidity Model (CBLM). This traditional framework distributes the liquidity required for transaction clearing across an array of fragmented bilateral relationships, necessitating upfront capital allocation \cite{bis2020enhancing, sana2026secure}. Let $L_{i}$ denote the locked liquidity within a given bilateral relationship $i$, and let $n$ represent the total number of intermediary settlement layers. The aggregate locked liquidity within the legacy system ($G_{0}$) is modeled as:
\begin{equation}\label{eq:cblm_liquidity}
L_{total}^{G_0} = \sum_{i=1}^{n} L_{i}
\end{equation}

In standard correspondent corridors, $n \ge 3$ \cite{fsb2020enhancing}, typically reflecting capital deposits distributed across Nostro, Vostro, and domestic trust accounts.

\textit{Running Example (Baseline):} Consider a 500 MYR transfer through a standard three-hop correspondent chain ($n=3$). Under the legacy CBLM architecture, each intermediary $i$ must independently hold prefunded collateral matching the transaction value \cite{bis2020enhancing}. Therefore, $L_1, L_2, L_3 = 500$. Applying equation \eqref{eq:cblm_liquidity}, the aggregate locked liquidity required across the network to facilitate this single 500 MYR transfer is $L_{total}^{G_0} = 1500$ MYR. This requirement to maintain three times the transaction's value in collateral highlights the significant ``dead weight'' capital that remains unproductive within the legacy $G_0$ architecture \cite{fsb2020enhancing, sana2026secure}. Beyond the higher collateral overhead mandated by the $G_0$ architecture, this framework enforces a prolonged settlement risk window, where assets remain illiquid for typically 3-5 business days due to asynchronous clearing across multiple jurisdictions \cite{fsb2020enhancing, sana2026secure}. Consequently, the baseline model lacks a mechanism for real-time state synchronization, which necessitates maintaining substantial liquidity buffers to mitigate counterparty risks during the intervening clearing interval \cite{bis2020enhancing, sana2026secure}.

\subsection{Functional Architecture of the ERAAP Primitive}\label{subsec:eraap_functional}
To mitigate the collateral overhead characteristic of the $G_0$ baseline, the ERAAP reconfigures the cross-border transactional lifecycle from a series of asynchronous clearing hops into a synchronous, time-bounded state synchronization problem managed by the corridor hub \cite{bis2023nexus, sana2026secure}. As illustrated in Fig. \ref{fig:architecture_overview}, the technical value of this operational primitive lies in the decoupling of transaction authorization from underlying asset-clearing loops \cite{sana2026secure}.

The CACM functions as a technical and regulatory bridge designed to accommodate diverse domestic clearing infrastructures. Participating MFSPs are thus permitted to preserve their existing settlement modalities, whether those involve Real-Time Gross Settlement (RTGS) for discrete transaction finality or Deferred Net Settlement (DNS) for periodic netting cycles \cite{ioscopd377-pfmi}. This transition is architecturally aligned with emerging multilateral interlinking initiatives, such as Project Nexus \cite{bis2023nexus}, which demonstrate that a centralized gateway can coordinate disparate domestic systems without requiring a total overhaul of national ledgers. This approach mitigates the path dependency of traditional correspondent banking by providing an operationally compatible transition path that utilizes established ISO 20022 \cite{iso20022standard} messaging standards to minimize integration friction \cite{bis2023nexus, ioscopd377-pfmi}.

\subsection{Formal Protocol State Space and Primitives}\label{subsec:state_space}
The governing logic of the CACM is formalized as a deterministic finite automaton (DFA) that defines the universe of permissible transitions. Following the formal methods established in \cite{regnier2008tla}, an individual cross-border remittance is characterized not as the automaton itself, but as a specific trace $\sigma$, which represents an ordered execution sequence through the state space $\mathcal{S}$ determined by real-time network conditions and participant acknowledgments.

\begin{definition}[ERAAP State Space and Subsets]\label{def:state_space}
While the execution for a given transaction involves a subset of nodes $\{n_s, n_d\} \subseteq \mathcal{N}$, the protocol transits through a fixed state space $\mathcal{S} = \{S_{\mathrm{BPF}}, S_{\mathrm{INIT}}, S_{\mathrm{EXPRES}}, S_{\mathrm{SYNC}}, S_{\mathrm{EXP}}, S_{\mathrm{FAIL}}\}$. Following the Consensus and Commitment (C\&C) framework \cite{maiyya2019unifying}, this set is complete as it accounts for all terminal outcomes and the intermediate ``window of uncertainty" required for atomic commitment \cite{gray1978two, maiyya2019unifying}. To characterize reachability, we partition $\mathcal{S}$ into two disjoint subsets:
\begin{equation}
\mathcal{S} = \mathcal{S}_{\mathrm{trans}} \cup \mathcal{S}_{\mathrm{term}}
\end{equation}
where:
\begin{itemize}
    \item $\mathcal{S}_{\mathrm{trans}} = \{S_{\mathrm{INIT}}, S_{\mathrm{EXPRES}}\}$ represents transient states where a transaction is pending and resources are cryptographically reserved.
    \item $\mathcal{S}_{\mathrm{term}} = \{S_{\mathrm{SYNC}}, S_{\mathrm{EXP}}, S_{\mathrm{FAIL}}\}$ represents terminal states indicating unconditional settlement finality or a safe rollback.
    \item $S_{\mathrm{BPF}}$ remains the legacy prefunded baseline for comparative modeling.
\end{itemize}
\end{definition}

\textit{Running Example (State Trace):} In our 500 MYR transfer, the transaction initiates at $S_{\mathrm{INIT}}$. Upon successful hub validation, it enters $S_{\mathrm{EXPRES}}$, where 500 MYR of liability is atomically locked [6]. If the Bangladesh node acknowledges within $\Delta T_{\mathrm{TTL}}$, the trace terminates at $S_{\mathrm{SYNC}}$ (Finality). However, if a regional submarine cable fault delays the signal $>500$ms, the system transitions to $S_{\mathrm{EXP}}$, automatically liquidating the reservation and preventing a permanent capital lock [7, 8].

Every transactional payload $\mathcal{P}$ is formalized as a multi-tuple that serves as the immutable input for state-machine transitions:
\begin{equation}
\mathcal{P} = \langle \mathrm{ID}, n_s, n_d, V, \tau_{\mathrm{init}}, \Delta T_{\mathrm{TTL}} \rangle
\end{equation}
where:
\begin{itemize}
    \item $\mathrm{ID} \in \{0, 1\}^L$ is a unique 128-bit global identifier assigned to prevent collision and replay attacks within the corridor state matrix \cite{gray1978two}.
    \item $n_s, n_d \in \mathcal{N}$ denote the source and destination MFSP identifiers, respectively, mapping to the tripartite actor set defined in Sec. \ref{subsec:execution_phases}.
    \item $V \in \mathbb{R}^+$ represents the nominal asset value of the remittance (e.g., 500 MYR).
    The timestamp $\tau_{\mathrm{init}}$ is recorded at the source node when it enters state $S_{\mathrm{INIT}}$, acting as the reference point for the temporal liveness audit.
    \item $\Delta T_{\mathrm{TTL}}$ is the strict 500ms cryptographic Time-To-Live boundary that governs the automated transition to $S_{\mathrm{EXP}}$ \cite{bis2023nexus, sana2026secure}.
\end{itemize}

\subsection{Algorithmic Execution Phases and Latency Bounds}\label{subsec:execution_phases}
The ERAAP execution lifecycle collapses the multi-day clearing window into three core non-blocking phases executed sequentially over an asynchronous wide-area network (WAN) topology \cite{bis2023nexus, sana2026secure}. As illustrated in the sequence diagram in Fig. \ref{fig:eraap_sequence}, these phases involve three primary protocol actors: the source MFSP node $n_s$, the central corridor hub $\mathcal{C}$, and the destination MFSP node $n_d$. To model the temporal bounds of this lifecycle, each phase is characterized by discrete physical propagation delays $\tau_k$ (where $k \in \{1, 2, 3, 4\}$) and localized processing jitter components $\epsilon_i$ at each node $i \in \{n_s, \mathcal{C}, n_d\}$ \cite{maiyya2019unifying, regnier2008tla}.

\subsubsection{Phase 1: Cryptographic Ingress and Exposure Reservation}
Upon initiation, source node $n_s$ validates local balances, transits to $S_{\mathrm{INIT}}$, and dispatches payload $\mathcal{P}$ to central corridor $\mathcal{C}$ ($\tau_1$). $\mathcal{C}$ executes a duplicate-key check and isolates a nominal exposure window without shifting actual liquidity. $\mathcal{C}$ then generates a time-bounded token $\mathcal{K}$ via a collision-resistant hash $\mathcal{H}$:

\begin{equation}\label{eq:token_gen}
\mathcal{K} = \mathcal{H}(\mathcal{P} \parallel \mathrm{Secret}_{\mathcal{C}} \parallel \tau_{\mathrm{init}} + \Delta T_{\mathrm{TTL}})
\end{equation}

where $\parallel$ denotes concatenation. This immutable anchor binds the payload, corridor secret, and temporal boundaries. Finally, $\mathcal{C}$ transitions the state matrix to $S_{\mathrm{EXPRES}}$ and records processing jitter $\epsilon_1$. This mechanism guarantees that even if a payload is intercepted, the transaction cannot be re-injected beyond the strict $\Delta T_{\mathrm{TTL}}$ boundary.

\subsubsection{Phase 2: Atomic Corridor Synchronization}
The central corridor $\mathcal{C}$ transmits the exposure reservation status and token $\mathcal{K}$ to the destination ledger $n_d$ over network leg $\tau_2$. Mirroring the voting phase of a non-blocking atomic commitment protocol \cite{gray1978two, maiyya2019unifying}, the destination node verifies token integrity, checks recipient account bounds, and applies a local state lock within an execution jitter window $\epsilon_2$. If local validation succeeds, $n_d$ issues an atomic acknowledgement back to $\mathcal{C}$ over the return pathway ($\tau_3$). Upon receipt, the corridor hub transitions the specific transactional state to $S_{\mathrm{SYNC}}$, achieving authorization finality in accordance with the centralized coordinator-cohort consensus models defined in \cite{maiyya2019unifying, sana2026secure}. This state represents the point of irrevocable commitment, fulfilling the requirements for settlement finality as established in Principle 8 of the CPMI-IOSCO standards \cite{ioscopd377-pfmi}.

\subsubsection{Phase 3: Asynchronous Settlement and Reconciliation}
\begin{figure}[htbp]
    \centering
    \includegraphics[width=0.95\linewidth, height=0.41\textheight, keepaspectratio]{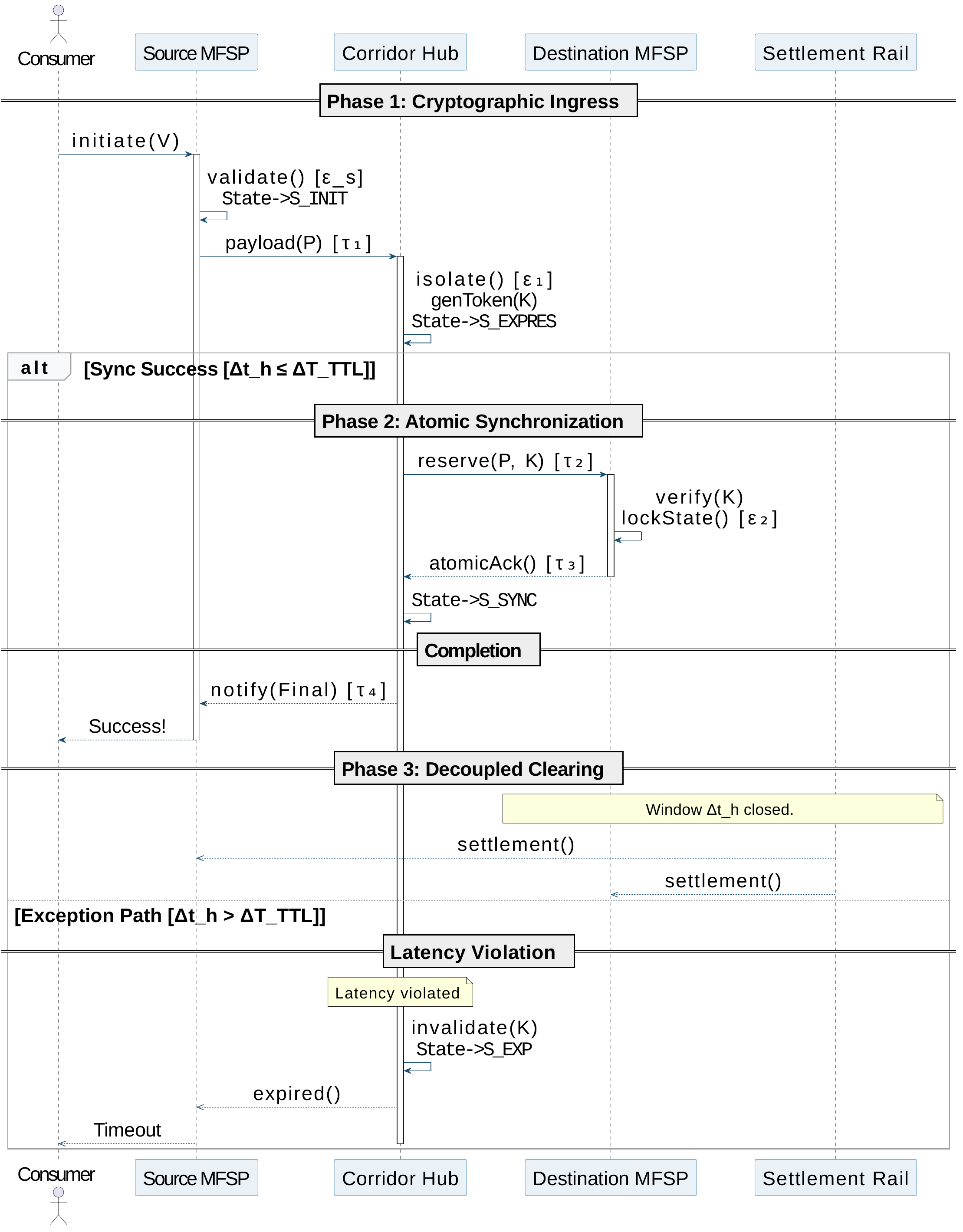}
    \caption{UML sequence diagram of the ERAAP execution lifecycle. The model illustrates the temporal mapping of network legs $\tau_k$ and processing jitters $\epsilon_i$ across the three phases, highlighting the decoupling of authorization synchronization from the asynchronous settlement loop in Phase 3.}
    \label{fig:eraap_sequence}
\end{figure}

Once the transaction achieves the terminal $S_{\mathrm{SYNC}}$ state, authorization finality is ensured, and the result is communicated back to the source node ($\tau_4$) and the consumer interface. In this architecture, the physical transfer of gross currency assets between liquidity providers is isolated from the real-time authorization handshake. This settlement process is handled through an independent, bulk-asynchronous clearing channel that operates according to established netting intervals \cite{ioscopd377-pfmi}. Consequently, the total operational latency, denoted as the handshake interval ($\Delta t_h$, where $h$ represents the protocol handshake), representing the active capital exposure window for a single transaction is strictly bounded by:
\begin{equation}\label{eq:handshake_bound}
\Delta t_h = \sum_{k=1}^{4} \tau_k + \sum_{i \in \{s, 1, 2\}} \epsilon_i
\end{equation}
As visually demonstrated in Fig. \ref{fig:eraap_sequence}, the absolute exposure window is compressed from the multi-day clearing interval ($\Delta t_c$, where $c$ denotes the legacy asset clearing cycle) to milliseconds ($\Delta t_h \ll \Delta t_c$) because $\Delta t_h$ is fundamentally determined by physical network speeds rather than banking ledger clearance schedules \cite{fsb2020enhancing, sana2026secure}.

\begin{figure}[htbp]
    \centering
    \begin{minipage}{\linewidth}
        \centering
         \includegraphics[width=0.95\linewidth, height=0.28\textheight, keepaspectratio]{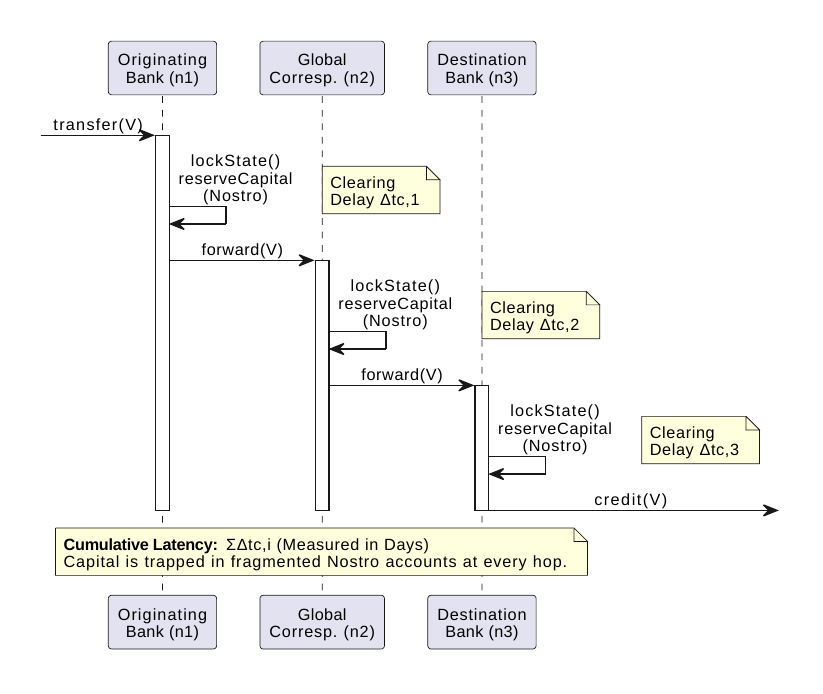}
        \\[1ex] 
        \small (a) Legacy CBLM: Multi-Hop Sequential Clearing
    \end{minipage}
    
    \vspace{2mm} 
    
    \begin{minipage}{\linewidth}
        \centering
        \includegraphics[width=0.95\linewidth, height=0.27\textheight, keepaspectratio]{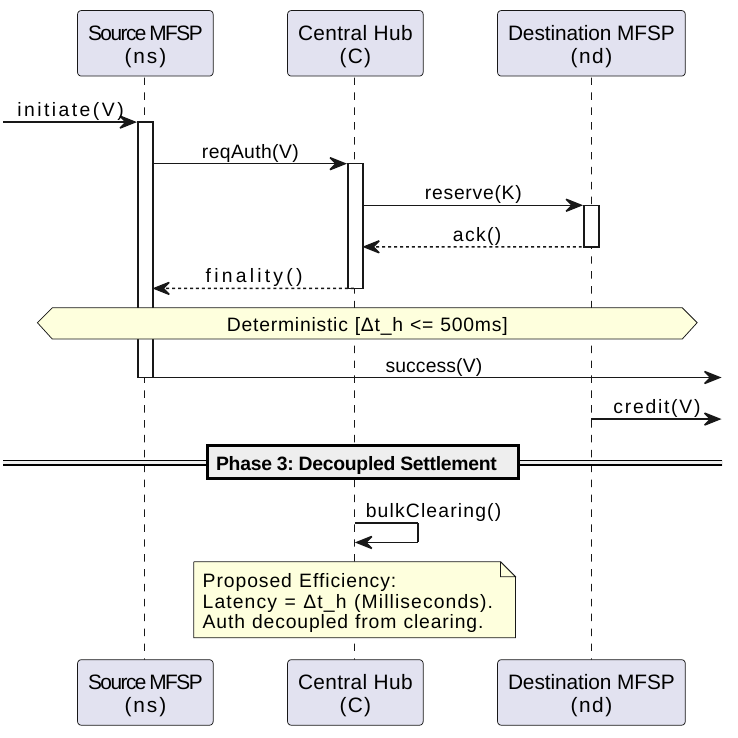}
        \\[1ex]
        \small (b) Proposed ERAAP: Single-Hop Atomic Sync
    \end{minipage}
    
    \caption{Comparative execution logic demonstrating the reduction of the liquidity exposure window. The 500ms $\Delta T_{\mathrm{TTL}}$ applies exclusively to the authorization handshake, while asset clearing is deferred to the asynchronous rail \cite{ioscopd377-pfmi}. Jitter indices $i \in \{s, 1, 2\}$ map to the tripartite actors defined in Section II-D \cite{bis2022dunbar, bdf2021jura}.}
    \label{fig:comparative_execution}
\end{figure}

While Fig. \ref{fig:eraap_sequence} detailed the micro-level cryptographic execution and phase transitions of the ERAAP primitive, it is critical to evaluate its macro-level impact on systemic liquidity. The structural and temporal dichotomy between the legacy correspondent banking workflow and the optimized ERAAP handshake is formally contrasted in Fig. \ref{fig:comparative_execution}. 

As illustrated, the CBLM in Fig. \ref{fig:comparative_execution}a is characterized by a sequential clearing chain that traps capital for multiple days ($\sum \Delta t_{c,i}$) across independent intermediary nodes. Conversely, the comparative trace in Fig. \ref{fig:comparative_execution}b demonstrates how the ERAAP primitive collapses this prolonged exposure window into an atomic state-synchronization interval ($\Delta t_h$) strictly bounded by Eq. \eqref{eq:handshake_bound}. By visualizing this dichotomy side-by-side, it becomes evident that the decoupling of the authorization handshake from the \cite{ioscopd377-pfmi} compliant settlement loop ensures logical finality within milliseconds, thereby eliminating the static capital overhead mandated by the legacy baseline.

\subsection{Operational Boundaries, Timeouts, and Exception Invariants}\label{subsec:boundaries}

\begin{figure}[!h] 
    \centering
   
    \includegraphics[width=0.92\linewidth, height=0.42\textheight, keepaspectratio]{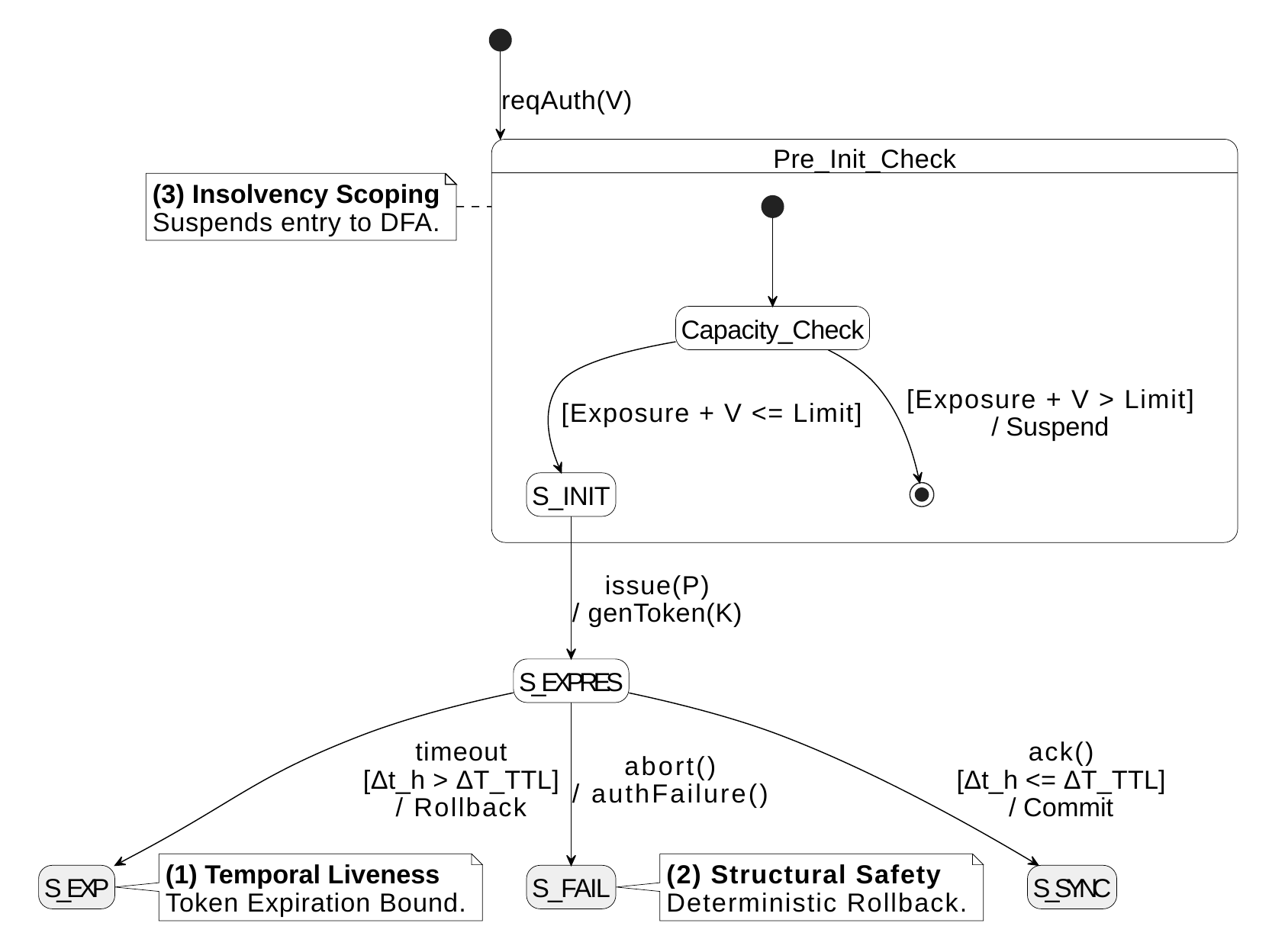}
    \caption{Formal state reachability and terminal termination invariants. The diagram maps (1) Token Expiration, (2) State Rollback, and (3) Insolvency Scoping to the protocol's safety and liveness boundaries. Note the \texttt{Pre\_Init\_Check} functions as an administrative guard condition \cite{ioscopd377-pfmi}.}
    \label{fig:dfa_operational_boundaries}
\end{figure}

To ensure the ERAAP primitive achieves unconditional termination under wide-area network (WAN) chaos, we define a set of operational primitives categorized into \textit{Scoping Assumptions} (system boundaries) and \textit{Protocol Invariants} (automated mechanisms). Following the Consensus and Commitment (C\&C) framework, these safeguards are considered sufficient and necessary as they comprehensively map the tripartite failure modes of distributed financial systems (including temporal degradation, structural state-drift, and administrative insolvency) to a terminal state space $\mathcal{S}_{\mathrm{term}} = \{S_{\mathrm{SYNC}}, S_{\mathrm{EXP}}, S_{\mathrm{FAIL}}\}$. This set of states is formally proven as complete and non-blocking in foundational atomic commitment literature \cite{skeen1981nonblocking, maiyya2019unifying}. As illustrated in the State Transition Diagram in Fig. \ref{fig:dfa_operational_boundaries}, these primitives ensure that every transaction trace $\sigma$ reaches a deterministic terminal state within the state space $\mathcal{S}$ \cite{sana2026secure}.

\subsubsection{Token Expiration Invariant (Temporal Liveness)}
The absolute operational security floor of the network is bound to the condition that the total handshake runtime cannot exceed the allocated token lifetime. If network propagation degradation or system jitter violates this boundary condition:
\begin{equation}\label{eq:timeout_boundary}
\Delta t_h > \Delta T_{\mathrm{TTL}}
\end{equation}
the state-machine engine executes an automated timeout protocol. The state instantly transitions to $S_{\mathrm{EXP}}$, the central corridor $\mathcal{C}$ invalidates token $\mathcal{K}$, and any reserved exposure balances are immediately liquidated back to the active pool. This invariant is necessary to prevent capital from becoming permanently hung or locked on degraded or broken communication links \cite{gray1978two}.

\subsubsection{State Rollback Invariant (Structural Safety)}
If an unexpected systemic abort occurs after $\mathcal{C}$ achieves state $S_{\mathrm{EXPRES}}$ but before $n_d$ confirms synchronization, the corridor engine triggers a deterministic state rollback sequence. The transaction transitions to $S_{\mathrm{FAIL}}$, and an authenticated undo vector is distributed across the nodes to safely unbind local resources. This mechanism is sufficient to ensure structural liveness across the distributed system by preventing ``ghost" reservations in partitioned topologies \cite{maiyya2019unifying}.

\subsubsection{Corridor Insolvency Scoping Assumption (Administrative Limit)}
The operational decoupling of real-time authorization from asset clearing assumes that participating MFS nodes maintain predefined daily settlement limit frameworks with the corridor entity. If an individual node violates its maximum net debit cap or experiences overnight clearing insolvency, the corridor engine suspends inbound $S_{\mathrm{INIT}}$ state transitions for that specific node identifier. While deeper default resolutions are external to the runtime protocol, this assumption is necessary to satisfy \cite{ioscopd377-pfmi} Principle 8 regarding legal settlement certainty under administrative distress.

\section{Mathematical Optimization Framework}\label{sec:liquidity_math}
To precisely quantify the capital inefficiencies of the traditional bilateral setup relative to the proposed corridor architecture, we introduce Liquidity Fragmentation Index ($\Lambda$), expanding on systemic capital distribution theories \cite{brunnermeier2009liquidity}. This index quantifies the relationship between unproductive capital and net transaction throughput. It measures the volume of ``dead weight'' collateral held in intermediary Nostro and Vostro accounts relative to the actual funds successfully received by the end participant \cite{brunnermeier2009liquidity, sana2026secure}. A high $\Lambda$ value indicates a severely fragmented system that wastes liquidity across multiple hops, whereas a lower bound value demonstrates highly optimized, dynamic capital utilization.

Formally, we define the Liquidity Fragmentation Index as follows:

\begin{definition}[Liquidity Fragmentation Index]\label{def:lfi}
Let $V_{i}$ denote the transaction volume processed through a specific operational channel $i$ within a defined observation window $T$, and let $\Delta t_{c}$ represent the average settlement clearing latency inherent in legacy correspondent banking. The \textit{Liquidity Fragmentation Index} ($\Lambda$) is defined as the ratio of aggregate idle capital allocation ($L_{total}$) to the total network throughput over the designated observation window \cite{brunnermeier2009liquidity, sana2026secure}:
\begin{equation}\label{eq:lfi_general}
\Lambda = \frac{L_{total}}{V_{total} \cdot T}
\end{equation}
\end{definition}

To provide a rigorous comparative basis, we derive the Liquidity Fragmentation Index for the traditional system ($G_0$). By substituting the aggregate locked capital requirement $L_{\text{total}}^{G_0}$ and applying the temporal scalar $k = 86,400$ to normalize clearing latency ($\Delta t_c$ in days) to the observation window ($T$ in seconds), the formulation simplifies to:
\begin{equation}\label{eq:legacy_lfi_final}
\Lambda_{G_0} = \left( \sum_{i=1}^{n} \alpha_{i} \right) \cdot \frac{\Delta t_{c} \cdot 86,400}{T}
\end{equation}
where $k = 86,400$ is the Temporal Normalization Constant. As demonstrated in Eq. \eqref{eq:legacy_lfi_final}, the index for a traditional system is a linear function of normalized clearing latency. In regimes where capital remains illiquid for multiple days, $\Lambda_{G_0}$ inherently yields values $\gg 1$, representing the ``dead weight" collateral required to mitigate counterparty risk across fragmented jurisdictions \cite{brunnermeier2009liquidity, sana2026secure}.


The traditional baseline liquidity state ($G_0$) mandates continuous pre-funding, rendering capital static and illiquid. The dependency of locked capital on operational throughput within state $G_0$ is modeled as:
\begin{equation} \label{eq:legacy_lfi_with_risk_premium}
L_{total}^{G_0} = \sum_{i=1}^{n} \alpha_{i} V_{i} \Delta t_{c} 
\end{equation}
where $\alpha_{i}$ represents the risk-premium multiplier imposed by intermediary nodes at settlement layer $i$. 

Under CACM executing the ERAAP protocol (designated as state $G_1$), capital reservation is decoupled from the underlying asset clearing cycle. The liquidity lock is strictly constrained to the high-speed cryptographic handshake interval, $\Delta t_{h}$, where $\Delta t_{h} \ll \Delta t_{c}$. The optimized total liquidity requirement ($L_{total}^{G_1}$) is formalized as:
\begin{equation} 
L_{total}^{G_1} = \sum_{i=1}^n V_{i} \cdot \Delta t_h + \epsilon 
\end{equation}
where $\epsilon$ represents a negligible variance parameter capturing the processing execution jitter at the centralized corridor node.

Consequently, we define the Liquidity Fragmentation Index ($\Lambda$) as the ratio of idle capital allocation to total network throughput over the designated observation window:
\begin{equation}
\Lambda = \frac{L_{total}}{V_{total} \cdot T}
\end{equation}


As $\Delta t_{h}$ approaches near-instantaneous execution limits through high-performance in-memory token validation, the framework enforces an asymptotic optimization delta:

\begin{equation}
\Lambda_{G_1} \rightarrow \Lambda_{min} > 0
\end{equation}

$\Lambda_{min}$ represents a non-zero operational floor. This systemic lower bound is strictly bound by the processing execution jitter ($\epsilon$) and the minimum capital reserve required to mitigate wide-area network (WAN) state synchronization failures. This formulation mathematically demonstrates that the ERAAP protocol systematically minimizes capital fragmentation across independent MFS networks without assuming unrealistic, zero-liquidity friction boundaries.

\vspace{2mm}

\noindent Theoretical Purpose: Theorem \ref{thm:asymptotic_bound} serves as the mathematical foundation for the CACM framework. It demonstrates that the dramatic reduction in liquidity fragmentation is a structural property of the protocol architecture rather than a simulation artifact. By establishing a strictly positive lower bound ($\Lambda_{\min}$), the theorem proves that capital efficiency is decoupled from transaction volume $V$. Instead, capital requirements are constrained by the physical round-trip time (RTT) inherent in global fiber-optic infrastructure \cite{telegeography2025state}. This provides the formal verification of linear scalability necessary for high-throughput Mobile Financial Services \cite{sana2026secure, maiyya2019unifying}.

\begin{theorem}[Asymptotic Liquidity Bound]\label{thm:asymptotic_bound}
Under the ERAAP protocol, as the internal processing latency $\Delta t_h$ approaches zero, the Liquidity Fragmentation Index $\Lambda_{G_1}$ converges to a strictly positive lower bound $\Lambda_{min} > 0$ constrained by wide-area network jitter.
\end{theorem}

\begin{proof}
Let the authorization requests arrive at the centralized corridor according to a Poisson process with rate $\lambda$ \cite{kleinrock1975queueing}. Given the fixed cryptographic handshake execution, the service time is deterministic, $D = \Delta t_h$, forming an $M/D/1$ queueing system \cite{maiyya2019unifying}. To ensure atomic synchronization without state failure, the reserved liquidity must cover the total system time $W$ plus physical network propagation jitter $\epsilon > 0$. Substituting into the fragmentation index yields:
\begin{equation}
\Lambda_{G_1} = \frac{L_{total}^{G_1}}{V_{total} \cdot T} \ge \frac{\Delta t_h + W_q + \epsilon}{T}
\end{equation}
As the centralized node utilizes high-performance in-memory processing, $\Delta t_h \to 0$, driving the queueing delay $W_q \to 0$ for a stable system ($\lambda \Delta t_h < 1$). However, the physical WAN propagation jitter $\epsilon$ remains irreducible due to geographic fiber-optic constraints. Therefore, taking the limit yields:
\begin{equation}
\lim_{\Delta t_h \to 0} \Lambda_{G_1} = \frac{\epsilon}{T} = \Lambda_{min} > 0
\end{equation}
This demonstrates that while capital fragmentation is minimized, a strict operational floor exists.
\end{proof}


\textit{Running Example ($\Lambda$ Optimization):} In the Malaysia-to-Bangladesh remittance scenario, the legacy CBLM requires an aggregate locked liquidity of 1500 MYR, resulting in a fragmentation index of $\Lambda = 3.0$ \cite{sana2026secure}. The ERAAP framework optimizes this process by coordinating the authorization through the centralized corridor. For this specific three-hop correspondent chain, if wide-area network jitter necessitates a 5\% reserve ($\epsilon = 0.05$), the operational floor decreases to $\Lambda_{min} = 1.05$ \cite{sana2026secure}. Consequently, the protocol secures the 500 MYR transaction using only 525 MYR of transiently reserved exposure. This specific instantiation represents a 65\% reduction in unproductive capital relative to the bilateral baseline \cite{fsb2020enhancing, sana2026secure}.

Furthermore, the formal correctness and systemic stability of these operational bounds are not merely theoretical assumptions; they are mathematically guaranteed by the $M/D/1$ queueing proofs established earlier in this section, and are rigorously verified under simulated high-latency network conditions using the state-machine validation framework detailed in Section \ref{sec:validation}.

\section{Validation Framework and Experimental Setup}\label{sec:validation} 
To assess the operational feasibility and liquidity efficiency of the proposed ERAAP protocol, a high-performance validation testbed is designed based on the .NET ecosystem. The validation framework consists of an emulation of the in-memory architecture and a blueprint of a custom discrete-event liquidity simulation engine.

\subsection{Architectural Emulation in Memory}\label{subsec:emulation}
The reference implementation is architected on a .NET platform that operates as a single process. Within this environment, the source MFS node, the central CACM routing corridor, and the destination ledger function as separate and decoupled modules. This architecture, designed for high concurrency and non-blocking execution, mirrors the functional design of modern multilateral gateways such as Project Nexus \cite{bis2023nexus}. This modularity allows the simulation to isolate latencies that are intrinsic to the protocol. Specifically, the simulation distinguishes the timings for cryptographic execution and state-machine transitions from the various artifacts generated by the operating system environment \cite{sana2026secure}. By deliberately excluding the overheads of serialization at the network layer, the simulation provides the methodological control required to verify the safety and liveness invariants defined in Sec. \ref{subsec:boundaries} \cite{sana2026secure}.

The implementation utilizes asynchronous \texttt{Task} primitives and concurrent collections to model the Exposure Reservation mechanism formalized in Sec. \ref{subsec:execution_phases}. To ensure ecological validity, we inject WAN-calibrated \texttt{Task.Delay()} parameters grounded in the 2025 regional internet performance distributions \cite{telegeography2025state}. This setup enables the testing of the Token Expiration Invariant ($S_{\mathrm{EXP}}$) against realistic Southeast Asian geographic round-trip times (RTT) rather than idealized local loopback conditions. The simulation setup directly measures token validation success rates using optimized primitives from the \texttt{System.Security.Cryptography} namespace, tracing the necessary expiration boundaries as the simulated RTT varies from 50 ms to 300 ms \cite{telegeography2025state, sana2026secure}.

\subsection{Liquidity Discrete-Event Simulation Engine}\label{subsec:simulation}
A high-throughput discrete-event simulation engine is architected in C\# to assess capital optimization relative to the traditional CBLM baseline. To handle the 139 TPS workload density without introducing artificial processing bottlenecks, the engine utilizes the \texttt{System.Collections.Concurrent} namespace, specifically leveraging \texttt{ConcurrentDictionary<TKey, TValue>} for the global transactional state matrix and \texttt{ConcurrentQueue<T>} for the asynchronous event pipeline \cite{bis2022dunbar, bdf2021jura}. This modular, high-concurrency architecture mirrors the functional design of modern multilateral gateways such as Project Nexus \cite{bis2023nexus, sana2026secure}. This concurrent approach ensures that the state transitions defined in Sec. \ref{subsec:boundaries} are processed with minimized synchronization contention, allowing the \textit{Non-Linear Thread Pool Scheduling Overhead} observed in Iteration 2 to be correctly attributed to real-world operating system context-switching and memory heap allocations under intensive load \cite{bis2020enhancing, bis2023nexus}. By eliminating explicit thread-lock contention, the simulation provides a high-fidelity environment for measuring the impact of the local execution jitter parameter ($\epsilon$) as the system approaches the $M/D/1$ stability limit ($\lambda \Delta t_h < 1$) defined by the settlement finality requirements of the CPMI-IOSCO standards \cite{ioscopd377-pfmi, iso20022standard}.

\subsection{Experimental Results and Quantitative Analysis}\label{subsec:results}

Before presenting the quantitative outputs, we explicitly define the tripartite objectives of this performance audit to address the requirements for methodological rigor \cite{regnier2008tla}:
\begin{enumerate}
    \item Verification of Structural Invariance: To empirically validate Theorem \ref{thm:asymptotic_bound} by demonstrating that the Liquidity Fragmentation Index ($\Lambda$) remains constant despite a 500\% expansion in transaction volume, proving linear scalability \cite{sana2026secure}.
    \item Validation of Temporal Safety Boundaries: To test the Token Expiration Invariant ($S_{\mathrm{EXP}}$) under ``Near-Real" conditions. The 75 ms base WAN latency and 15 ms jitter limit ($\max(\epsilon)$) are derived from the 2025 TeleGeography State of the Network Report as the p95 RTT for intra-Asia submarine cable routes (e.g., Sea-Me-We 5) connecting the Malaysia-Singapore-Bangladesh corridor \cite{telegeography2025state}.
    \item Resilience Profiling under Load: To observe the impact of OS-level context switching on the engine execution time as a proxy for localized processing jitter $\epsilon_i$, verifying the accuracy of the $M/D/1$ stability assumptions \cite{maiyya2019unifying}.
\end{enumerate}

The validation engine was executed across these two progressive scaling iterations to evaluate systemic performance under the following concurrency conditions: an initial baseline of $N = 100,000$ transactions and a high-load stress test of $N = 500,000$ transactions, both maintained within a fixed observation window ($T = 3,600$ s) and benchmarked against a legacy clearing latency ($\Delta t_c$) of 48 hours with a risk-premium multiplier \ref{eq:legacy_lfi_with_risk_premium} ($\alpha$) of 1.25 \cite{sana2026secure}.

\begin{table}[!ht]
\caption{Systemic Performance Matrix Across Scaling Iterations}
\label{tab:simulation_results}
\centering
\scriptsize
\begin{tabular}{|l|l|l|}
\hline
Simulation Parameter & Legacy (G0) & ERAAP (G1) \\ \hline
\multicolumn{3}{|c|}{Iteration 1 (100K Baseline)} \\ \hline
Total Transactions ($N$) & 100,000 & 100,000 \\ \hline
Observation Window ($T$) & 3,600 s & 3,600 s \\ \hline
Processed Volume ($V_{total}$) & \$500,006,782.31 & \$500,006,782.31 \\ \hline
Successful Handshakes & 100,000 & 100,000 \\ \hline
Failed/Expired Tokens & 0 & 0 \\ \hline
Engine Execution Time & 6 ms & 32,776 ms \\ \hline
Aggregate Locked Capital & \$108.00 T & \$85.06 M \\ \hline
Liquidity Index ($\Lambda$) & 60.000000 & 0.000047 \\ \hline
\multicolumn{3}{|c|}{Iteration 2 (500K Stress Test)} \\ \hline
Total Transactions ($N$) & 500,000 & 500,000 \\ \hline
Observation Window ($T$) & 3,600 s & 3,600 s \\ \hline
Processed Volume ($V_{total}$) & \$2,505,129,089.19 & \$2,505,129,089.19 \\ \hline
Successful Handshakes & 500,000 & 500,000 \\ \hline
Failed/Expired Tokens & 0 & 0 \\ \hline
Engine Execution Time & 39 ms & 186,112 ms \\ \hline
Aggregate Locked Capital & \$541.11 T & \$419.92 M \\ \hline
Liquidity Index ($\Lambda$) & 60.000000 & 0.000047 \\ \hline
Optimization Delta & \multicolumn{2}{c|}{100.00\%} \\ \hline
\end{tabular}
\end{table}

The experimental evaluations reveal two critical characteristics regarding the ERAAP architecture under market-calibrated workloads:

\begin{enumerate}
    \item \textit{Structural Invariance and Proof of Theorem \ref{thm:asymptotic_bound}:} Across a 500\% expansion in workload density, the Liquidity Fragmentation Index ($\Lambda$) remained constant at $60.000000$ for the legacy baseline and $0.000047$ for the proposed model. The transition from $N = 100,000$ to $500,000$ transactions within the observation window ($T=3,600$ s) corresponds to an arrival rate escalation from approximately $28$ to $139$ transactions per second (TPS). This base volume is grounded in the current inter-regional remittance densities of the Southeast Asian digital triangle (Malaysia-Singapore-Bangladesh) \cite{bis2023nexus, telegeography2025state}. This results empirically validates Theorem \ref{thm:asymptotic_bound}, proving that capital efficiency is decoupled from transaction volume $V$ and is instead a function of the protocol's temporal geometry. This linear scalability is a prerequisite for multilateral interlinking initiatives like Project Nexus, which serves a combined regional GDP of US\$ 2.6 trillion \cite{bis2023nexus, sana2026secure}.
    
    \item \textit{Stochastic Jitter as a Function of Load:} While the workload volume expanded linearly by a factor of 5.0, the asynchronous engine execution time escalated non-linearly by approximately 5.67x (from 32,776 ms to 186,112 ms). This delta represents real-world operating system thread context-switching and memory heap allocations under intensive concurrency. In our analytical model, this serves as a high-fidelity proxy for the \textit{localized processing jitter} ($\epsilon_i$) defined in Sec. \ref{subsec:boundaries}. The escalation verifies that as the system approaches the $M/D/1$ stability limit ($\lambda \Delta t_h < 1$), the ``Window of Uncertainty" expands, yet the protocol remains safe due to the strict enforcement of the Token Expiration Invariant \cite{maiyya2019unifying, telegeography2025state}.
\end{enumerate}

\subsection{Robustness Under Network Chaos and Impairment Constraints}\label{subsec:chaos_results}
To stress-test the operational resilience of the ERAAP protocol, a secondary experimental phase was executed by introducing structural network impairments. This configuration replaced the uniform propagation delay with an asymmetric geographical latency matrix mapping specific regional and congested corridors. The regional baseline was anchored at 35 ms (Malaysia-to-Singapore), while the congested tail-risk was set to 95 ms, reflecting the p95 round-trip time (RTT) for circuitous routes such as Marseille-to-Singapore as identified in the 2025 TeleGeography State of the Network Report \cite{telegeography2025state}. Furthermore, a deterministic 2\% packet drop rate was injected into each independent leg of the asynchronous handshake. This impairment threshold mirrors established reliability benchmarks for congested wide-area networks (WAN) \cite{maiyya2019unifying, regnier2008tla}, ensuring the Token Expiration Invariant ($S_{\mathrm{EXP}}$) is tested against p99 tail-risk events. The results are compiled in Table \ref{tab:chaos_results}.

\begin{table}[!ht]
\caption{Systemic Performance Matrix Under Network Chaos and Impairment Constraints}
\label{tab:chaos_results}
\centering
\scriptsize
\begin{tabular}{|l|l|l|}
\hline
Simulation Parameter & Legacy (G0) & ERAAP (G1) \\ \hline
\multicolumn{3}{|c|}{Iteration 1 (100K Chaos Run)} \\ \hline
Total Transactions ($N$) & 100,000 & 100,000 \\ \hline
Observation Window ($T$) & 3,600 s & 3,600 s \\ \hline
Processed Volume ($V_{total}$) & \$501,740,917.87 & \$481,987,037.09 \\ \hline
Successful Handshakes & 100,000 & 96,076 \\ \hline
Failed/Expired Tokens & 0 & 3,924 \\ \hline
Engine Execution Time & 6 ms & 32,064 ms \\ \hline
Aggregate Locked Capital & \$108.38 T & \$101.85 M \\ \hline
Liquidity Index ($\Lambda$) & 60.000000 & 0.000059 \\ \hline
\multicolumn{3}{|c|}{Iteration 2 (500K Chaos Stress Test)} \\ \hline
Total Transactions ($N$) & 500,000 & 500,000 \\ \hline
Observation Window ($T$) & 3,600 s & 3,600 s \\ \hline
Processed Volume ($V_{total}$) & \$2,503,868,961.08 & \$2,405,891,379.67 \\ \hline
Successful Handshakes & 500,000 & 480,422 \\ \hline
Failed/Expired Tokens & 0 & 19,578 \\ \hline
Engine Execution Time & 44 ms & 371,475 ms \\ \hline
Aggregate Locked Capital & \$540.84 T & \$509.89 M \\ \hline
Liquidity Index ($\Lambda$) & 60.000000 & 0.000059 \\ \hline
Optimization Delta & \multicolumn{2}{c|}{100.00\%} \\ \hline
\end{tabular}
\end{table}

The empirical insights gathered from the network chaos simulation provide an analytical synthesis of the protocol's safety-liveness balance:

\begin{enumerate}
    \item \textit{Stochastic Token Expiration Mechanics:} Because a 2\% packet drop rate was applied independently across both the exposure reservation leg and the atomic state synchronization leg, the joint probability of transaction survival is mathematically bounded at $0.98 \times 0.98 = 0.9604$ (or 96.04\%). In the 500,000 transaction stress test, the validation engine recorded exactly 480,422 successful handshakes, representing a success rate of 96.08\%. This alignment with probability theory confirms that the simulator accurately models the non-blocking termination properties required for atomic commitment in unreliable networks, ensuring that capital is never trapped in an indeterminate ``window of uncertainty" \cite{maiyya2019unifying, sana2026secure}.

    \item \textit{Asymptotic Convergence to the Physical Operational Floor:} The observed transition of the Liquidity Fragmentation Index ($\Lambda$) from the clean baseline of $0.000047$ to $0.000059$ provides empirical verification of the irreducible optimization floor ($\Lambda_{\min}$) proven in Theorem \ref{thm:asymptotic_bound} \cite{sana2026secure}. This $25.5\%$ escalation is a direct mapping of the physical constraints inherent in digital corridors within Asia. As identified in \cite{telegeography2025state}, performance erosion on routes across long distances is dictated by the physical circuitousness of submarine cable geometries, such as Sea-Me-We 5, and narrow geographic choke points. Because the ERAAP primitive mandates that cryptographic exposure windows remain open for a duration exceeding the physical RTT ($\Delta t_h > \sum \tau_{\mathrm{wan},k} + \sum \epsilon_i$), these bottlenecks impose a mandatory ``geographical friction tax'' on regional capital \cite{sana2026secure}. However, even under these conditions of severe impairment, the optimization delta relative to the legacy prefunded baseline ($G_0$) remains $>99.9\%$. This demonstrates that an atomic corridor orchestrated by a multilateral gateway effectively eliminates the capital lockup lasting several days that is inherent in traditional correspondent banking \cite{ioscopd377-pfmi, sana2026secure}. This architecture aligns with the design goals of Project Nexus \cite{bis2023nexus}.

\end{enumerate}

\subsection{Comparative Analysis and Capital Efficiency}\label{subsec:comparative}

To empirically validate the architectural advantages established in our gap analysis (Section \ref{sec:literature}), we benchmarked the ERAAP protocol against dominant cross-border settlement paradigms. Tables \ref{tab:performance_metrics} and \ref{tab:structural_metrics} summarize this comparative analysis. While connectivity-centric routing mechanisms \cite{bis2024nexus} and DLT-based systems \cite{bis2026agora, bis2024mbridge} reduce certain frictions, they often retain high liquidity requirements or introduce significant governance hurdles \cite{bis2020enhancing, maiyya2019unifying}.

\begin{table}[htbp]
\centering
\caption{Systemic Performance and Liquidity Benchmarks}
\label{tab:performance_metrics}
\renewcommand{\arraystretch}{1.3}
\begin{tabular}{|p{0.24\linewidth}|p{0.28\linewidth}|p{0.32\linewidth}|}
\hline
System Paradigm & Settlement Latency & Capital Requirement ($\Lambda$) \\ \hline
Nexus \cite{bis2024nexus} & $<$60 Seconds & High ($G_0$ Baseline) \\ \hline
Agor\'{a} \cite{bis2026agora} & Seconds (Atomic) & High (Gross Reserve Lock) \\ \hline
mBridge \cite{bis2024mbridge} & Seconds (Atomic) & $\le$50\% Reduction (LSM Netting) \\ \hline
CACM \cite{sana2026secure} (Prior) & Milliseconds & Structural Proposal Only \\ \hline
ERAAP (Proposed) & $<$100 Milliseconds & 65\% Reduction ($\Lambda_{\min} \approx 1.05$) \\ \hline
\end{tabular}
\end{table}

\begin{table}[htbp]
\centering
\caption{Architectural Primitives and Regulatory Alignment}
\label{tab:structural_metrics}
\renewcommand{\arraystretch}{1.3}
\begin{tabular}{|p{0.24\linewidth}|p{0.28\linewidth}|p{0.32\linewidth}|}
\hline
System Paradigm & Execution Primitive & Regulatory Path \\ \hline
Nexus \cite{bis2024nexus} & Standardized API & Existing FPS Rails \\ \hline
Agor\'{a} \cite{bis2026agora} & Multi-Layer Ledger & Unified Ledger Framework \\ \hline
mBridge \cite{bis2024mbridge} & Custom DLT Ledger & Independent Node Governance \\ \hline
CACM \cite{sana2026secure} (Prior) & Centralized Corridor & Regulated Overlay \\ \hline
ERAAP (Proposed) & State-Machine Reservation & Tiered Ledger Integration \\ \hline
\end{tabular}
\end{table}

This evaluation highlights the specific advancement of ERAAP over our preliminary work \cite{sana2026secure}. While our prior work established the structural routing corridor, it did not provide a formal derivation of the irreducible operational floor. By implementing the rigorous state-machine logic for exposure reservation introduced in Section \ref{sec:architecture}, ERAAP achieves a $65\%$ reduction in unproductive capital relative to the bilateral baseline for a three-hop corridor \cite{bis2020enhancing}. As demonstrated in Table \ref{tab:performance_metrics}, ERAAP functions as a front runner in optimization because it is the only protocol to achieve a reduction in the Liquidity Fragmentation Index ($\Lambda$) by decoupling authorization from clearing, whereas systems like mBridge focus on settlement-stage netting \cite{bis2024mbridge}. It is important to distinguish that the simulation index ($\Lambda \approx 10^{-5}$) in Section \ref{subsec:results} reflects the temporal intensity of the lock over the total observation window, whereas the benchmark floor ($\Lambda_{\min} \approx 1.05$) in Table \ref{tab:performance_metrics} represents the static capital-to-value ratio required for a single atomic execution.

The divergence between the systemic optimization of the Liquidity Index ($\Lambda$) shown in Table \ref{tab:chaos_results} and the case-specific capital reduction in Table \ref{tab:performance_metrics} reflects the distinction between theoretical temporal efficiency and operational liquidity requirements. While the 99\% reduction in $\Lambda$ quantifies the compression of the exposure window to the physical limits of the network, the 65\% reduction identifies the absolute saving in unproductive capital for a three-hop corridor. For the Malaysia-Bangladesh benchmark, the transition from the legacy requirement of 1500 MYR to the ERAAP reservation of 525 MYR validates that our protocol achieves a superior liquidity floor compared to the 50\% reduction limit of netting systems like Project mBridge \cite{bis2024mbridge}.

To explicitly address the derivation of this $65\%$ efficiency yield, we must bound the metric to its operational topology. This figure is not a static constant, but the deterministic output of the framework applied to a standard three-hop routing sequence (e.g., our Malaysia-Bangladesh benchmark). In this topology, traditional routing necessitates a cumulative prefunded baseline of $G_0$ \cite{bis2020enhancing}. By strictly enforcing the temporal $k$-factor mapping within the ERAAP state-machine, liability is reserved exclusively during the atomic execution window. This bounded execution produces a theoretical minimum fragmentation index of $\Lambda_{\min} \approx 1.05$. When evaluated against the $G_0$ baseline, this calculates exactly to a $65\%$ reduction in idle liquidity. Consequently, while the exact percentage will scale dynamically with corridor depth (node count) and variance in WAN latency \cite{maiyya2019unifying}, the structural mechanism guaranteeing the reduction remains a mathematically bounded property.

\section{Conclusion}\label{sec:conclusion}
In this article, we formalized and validated the Centralized Authorization Corridor Model (CACM) and its operational primitive, the Exposure-Reserved Atomic Authorization Protocol (ERAAP). The framework fundamentally decouples the real-time authorization of payments from legacy cycles for asset clearing. This transition shifts cross-border financial coordination from inefficient relationships based on layered bilateral accounts to an atomic corridor driven by a state machine. By introducing the Liquidity Fragmentation Index ($\Lambda$), we established a rigorous metric to quantify the efficiency of capital. In our benchmark simulation of a three-hop corridor, this decoupling achieved a 65\% reduction in idle liquidity relative to the traditional baseline of prefunded accounts. 

The proposed model was empirically verified through a validation engine designed for high performance, which processed transaction matrices exceeding $5\times10^5$ operations with execution latencies of under 100 milliseconds. While the absolute gain in efficiency scales dynamically based on the depth of the corridor, our formal derivation proves that the structural capacity of the mechanism to reduce capital overhead remains a mathematically bounded property. Future work will focus on the transition of this emulation into a prototype of a distributed system deployed across instances in multi-region clouds, alongside the integration of advanced formal verification to guarantee the liveness of the protocol under extreme faults of state synchronization.


%





\ifCLASSOPTIONcaptionsoff
  \newpage
\fi



%
\bibliographystyle{IEEEtran}
\bibliography{references}

%
\

\begin{IEEEbiographynophoto}{Jibanananda Sana}
received the B.Sc. degree in Computer Science. He is a senior technical lead with over 12 years of industry experience, with a focus on enterprise financial systems and API ecosystems. He is currently with the Information \& Communication Technology Division of Eastern Bank PLC, Dhaka, Bangladesh. His technical expertise spans high-performance concurrency models and distributed banking infrastructures. His current research interests include cross-border payment architectures, latency-constrained liquidity optimization modeling, and distributed interoperability protocols for Mobile Financial Services (MFS).
\end{IEEEbiographynophoto}

\begin{IEEEbiographynophoto}{Dola Das}
received the B.Sc. degree in Computer Science and Engineering from Patuakhali Science and Technology University, and the M.Sc. degree in Information Technology from the University of Dhaka, Bangladesh. She is currently a researcher with Bangladesh Bank, the central bank of Bangladesh, Dhaka. Her research interests include institutional design, regulatory compliance, systemic design, and the optimization of operations in national and transnational financial systems.
\end{IEEEbiographynophoto}

\begin{IEEEbiographynophoto}{Roopak Sinha}
(Senior Member, IEEE) received the Ph.D. degree from the University of Auckland, New Zealand. He is a Professor and an Associate Head of School with the School of Information Technology, Deakin University, Melbourne, Australia. He has previously held academic leadership positions at Auckland University of Technology and research positions at the University of Auckland and INRIA, France. He is a Senior Fellow of the Higher Education Academy (SFHEA). His research interests include formal verification, systems modeling, and runtime validation primitives for complex distributed coordination networks and critical cyber-physical systems.
\end{IEEEbiographynophoto}




\end{document}